# Bidirectional Transient Amplification in Cascaded Time-Modulated Metasurfaces Toward External Wave Interference Detection

**Md Rakibul Alam Bhuyan[1,a], Minhajul Amin[1,a], Tonmoy Chandra Dey[1,a], Ehatasham Haque[2,b], Jannatul Shahrin Shoshi[2,b,c*], Mahdy Rahman Chowdhury[2,b,c*]**

[1]*Department of Electrical and Electronic Engineering, Sylhet Engineering College.*
[2]*Department of Electrical and Computer Engineering, North South University, Basundhara, Dhaka, 1229, Bangladesh.*
[a]*Mahdy Research Academy*
[b] *NSU Optics Lab, North South University, Dhaka, Bangladesh*
[c] *NSU Center of Quantum Computing, North South University, Dhaka, Bangladesh*

Corresponding Authors:
*mahdy.chowdhury@northsouth.edu
*shahrinshoshi09@gmail.com

## Abstract

In the field of radio frequency engineering, metasurfaces offer a plethora of design options and advanced applications. Particularly, time-varying metasurfaces can inject energy into surface waves, but the role of the order in which spatially separated parts are switched has not been studied. Using full-wave EM/circuit co-simulation in CST, we use a setup that switches the first four cells (A) and the last four cells (B) of an eight-cell varactor metasurface in two orders: A then B (forward, A+B) and B then A (reverse, B+A). The two orders deliver nearly the same RF energy at the output port (9.25 vs 8.18 nJ), reach similar peak powers (99 vs 90 W; 0.55-0.61 MV/m near the surface) and differ by only 0.5-1 dB in gain. They differ strongly in timing: stage 1 carries 0.30 nJ in the forward order and 4.8 nJ in the reverse order. The RF energy exceeds that of the incident pulse by about 48 dB, suggesting that the bias step contributes substantially to the observed output. We propose using this reproducible timing fingerprint as an internal reference for detecting external waves.

# 1. Introduction

Ever since the dawn of electromagnetic material design, spatial manipulation has been the ubiquitous approach. However, with the advent of temporal manipulation, the capabilities of artificial photonic structures have been substantially augmented [1, 2]. Over the past decade, time-varying media have enabled a plethora of exotic wave phenomena, including magnetless nonreciprocity, frequency conversion, pulse shaping, and synthetic dimensions [1, 3–6]. Among these developments, photonic time crystals (PhTCs) have emerged as a particularly rich platform [7–9]. PhTCs are artificial materials whose electromagnetic properties are uniformly modulated in time at scales comparable to the wave period [9]. Unlike spatial photonic crystals, which exhibit frequency bandgaps [10], PhTCs possess momentum (wavevector) bandgaps within which electromagnetic modes grow exponentially in time as energy is extracted from the temporal modulation [9, 11]. This non-Hermitian amplification mechanism has been linked to parametric amplification in electrical circuits and nonlinear optics [9] and has inspired applications ranging from threshold-less lasing to enhanced emission [8] and sensing [12].

From a practical standpoint bulk PhTCs face stringent requirements, namely, uniform volumetric modulation of material properties with complex pumping networks that introduce parasitic interference [13]. To overcome these limitations, metasurface-based PhTCs have been proposed, in which a two-dimensional array of subwavelength elements is temporally modulated, preserving the essential physics while drastically simplifying implementation [13]. A particularly promising route involves reactive impedance boundaries, where surface waves propagate along a capacitive metasurface and a sudden change in surface reactance induces frequency conversion and amplification of both forward and backward surface waves [14].

A natural yet unexplored extension of single temporal jumps is cascaded switching. This means, dividing the metasurface into spatially distinct sections and actuating them sequentially in time. Such cascading deposits energy into the system in multiple steps, potentially achieving higher amplification than a single jump. The directional order of cascading, whether the leading section switches first (forward sequence) or the trailing section switches first (reverse sequence), should critically influence the amplification dynamics. This is because surface waves possess a defined propagation direction and a finite group velocity. Despite its fundamental and practical importance, this directional dependence has not been systematically investigated.

In this work, we address this gap by studying forward, turning on switch A and then B (A+B sequence), and the reverse, turning on switch B and then A (B+A sequence), cascaded temporal discontinuities in a capacitive metasurface. Using full-wave CST Studio Suite simulations, we analyze the time-domain voltage, instantaneous power, electric-field magnitude, spectrograms, accumulated energy, and near-field snapshots for both sequences. We show that the two sequences yield quantitatively distinct amplification signatures and propose that this calibrated difference can serve as a reference for detecting external free-space wave interference. When an unknown wave interacts with the surface during the amplification window, the measured forward-plus-reverse response deviates from the baseline, enabling identification of the interfering wave.

## 2. Background

The manipulation of electromagnetic waves through temporal modulation has evolved from foundational theoretical concepts to experimentally realized platforms, with cascaded and directional switching representing the next frontier. Below we outline some of the foundational events that led to the core ethos of this paper.

### 2.1 Temporal Boundaries and Wave Amplification

According to the work done by Morgenthaler, an abrupt change in temporal boundary conserves momentum while converting frequency [15]. Unlike spatial interfaces, where energy conservation dictates the scattering amplitudes, temporal boundaries are non-Hermitian in nature. This means energy can be exchanged with the external agent that modulates the medium, leading to amplification or attenuation [1, 2]. Consequently, Xiao, Maywar, and Agrawal derived the reflection and transmission coefficients for electromagnetic waves at a temporal boundary [16], establishing the foundational Fresnel-like relations that govern the forward and backward wave amplitudes. Afterwards, Mendonça and Shukla further developed the concepts of time refraction and time reflection [17], clarifying the symmetry between spatial and temporal scattering processes.

Interestingly, the first experimental confirmations of temporal boundary physics emerged in plasma systems, where rapid ionization or density changes produced frequency up-conversion of electromagnetic radiation [18, 19]. Later, these concepts were extended to engineered photonic structures, including time-varying transmission lines [20], leaky waveguides [21], and graphene sheets [22, 23]. Ultrafast laser excitation can likewise abruptly change a material’s optical response, for example in laser-induced metallization of silicon [24]. The theoretical framework for temporal discontinuities in complex media such as anisotropic, chiral, and magnetized plasma has since been substantially generalized, revealing phenomena such as temporal beam splitting [25], inverse prisms [26], temporal aiming [27], and polarization conversion [28, 29].

### 2.2 Photonic Time Crystals and Momentum Bandgaps

The periodic temporal modulation of material properties gives rise to photonic time crystals which are the temporal analogs of spatial photonic crystals [7, 11]. Asgari et al. derive the fundamental electromagnetic equations governing PhTCs and the momentum bandgaps [9]. Within the momentum bandgap, eigenmodes possess complex frequencies, and the field amplitudes grow exponentially in time. It is important to note, this is a direct consequence of the non-conservation of energy in time-varying systems [30, 31]. Leading up to these Lustig, Sharabi, and Segev explored the topological aspects of PhTCs, revealing nontrivial phases and edge states in the temporal domain [11]. Lyubarov et al. demonstrated that amplified emission and lasing can occur in PhTCs, showing that radiation corresponding to the momentum bandgap is exponentially amplified regardless of the source [8].

Recent work has extended the PhTC concept to active and non-Foster materials. Li et al. showed that non-Foster permittivity modulation broadens momentum bandgaps without bounds and provides a gain rate that increases linearly with momentum, enabling exponential amplification down to zero frequency [32]. The connections between PhTC amplification and parametric amplification mechanisms in electrical circuits and nonlinear optics have been systematically elaborated in existing research literature [9].

## 2.3 Metasurface-Based Photonic Time Crystals and Surface-Wave Amplification

The experimental realization of bulk PhTCs poses severe challenges due to the need for uniform volumetric modulation. Wang et al. addressed this by introducing metasurface-based PhTCs, in which a two-dimensional array of subwavelength elements is temporally modulated, preserving the essential momentum bandgap physics while enabling practical implementation and direct free-space excitation [13]. In a related theoretical work, Wang, Mirmoosa, and Tretyakov investigated surface-wave propagation along reactive boundaries subject to temporal discontinuities of effective surface parameters [14]. They showed that by switching the surface reactance, the phase velocity of surface waves can be fully controlled, and the power of both reflected and transmitted surface waves can be amplified. They further demonstrated that switching a capacitive boundary to an inductive one converts a propagating surface wave into a static magnetic-field distribution. This is often known as a frozen wave, which can be metaphorically melted and restored to a propagating wave by switching back to the capacitive state [14].

The gain of surface-wave amplification at a temporal boundary was rigorously quantified, showing that the gain is always larger than unity gain when the surface capacitance decreases, corresponding to a frequency upshift [14]. The reflection and transmission coefficients for the electric field at a surface-wave temporal boundary were derived from the continuity of the tangential electric and magnetic fields, yielding $T_E = \frac{1}{2}\left(1 + \frac{\omega_1}{\omega_0}\right)$ and $R_E = \frac{1}{2}\left(1 - \frac{\omega_1}{\omega_0}\right)$ [14]. These results provide the theoretical foundation for the amplification mechanism exploited in the present work.

## 2.4 Spatiotemporal Metasurfaces, Cascading, and Sensing

In relation to prior work, successive spatial and temporal modulation have opened up new avenues of different research perspectives. Spatiotemporal modulation for metasurfaces allows simultaneous manipulation of radiated and surface-confined waves, enabling beam shaping, harmonic control, and multiplexing [33–35]. These platforms have demonstrated capabilities in adaptive beamforming, interference suppression, and multipath exploitation for wireless communication [34, 36]. The sensing potential of space-time coding metasurfaces has been assessed by dos Santos et al., who exploited the frequency scattering of periodically switched elements for target detection, localization, and classification [37]. Additionally, metasurfaces also provide a flexible platform for controlling waves in applications such as on-chip optical manipulation of particles [38].

Cascading of temporal boundaries introduces a new degree of freedom, meaning, the sequential deposition of energy in multiple steps. The concept of temporal slabs, finite-time intervals of modulated material, has been explored for anti-reflection coatings and temporal Fabry-Pérot interference [39, 40]. The idea of cascading multiple temporal discontinuities was discussed in the context of surface-wave amplification, where each jump accumulates energy in the transmitted and reflected waves [14]. However, the directional dependence of cascaded switching has not been systematically investigated.

Sensing based on photonic time crystals has recently gained attention. Tripathi et al. demonstrated that balanced gain and loss modulation in a PhTC creates temporal exceptional points, offering enhanced sensitivity to external perturbations [12]. Distinguishing targets from small differences in their optical response has also been shown in on-chip systems [41], which motivates differential schemes such as the one proposed here. The characteristic perturbation response near an exceptional point amplifies the system’s reaction to minute changes in the environment, enabling temperature estimation and other sensing modalities. These developments highlight the potential of time-varying systems for detection applications, but the use of cascaded directional switching for differential interference detection remains unexplored.

## 3. Setup Design

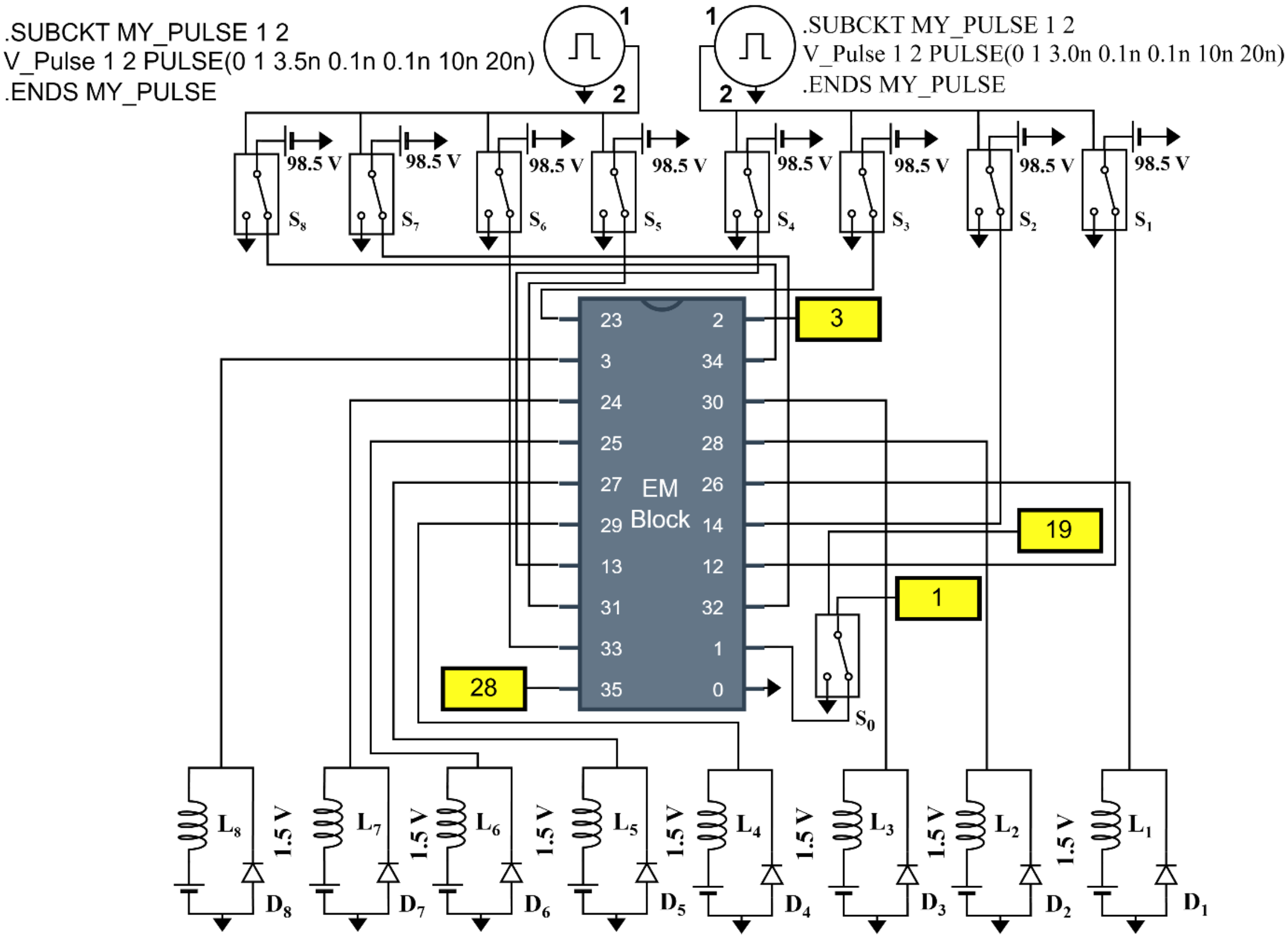

Figure 1: Schematic representation of the simulation setup. (a) Perspective view of the structure, showing the arrangement of the components. (b) Top-down view highlighting the connection pathways and key elements. (c) Control circuit schematic of the meta-surface design used to modulate and control the meta-surface design block.

### 3.1 Metasurface Design

The metasurface consists of eight unit cells arranged along the propagation direction, implemented as a capacitive impedance boundary over a grounded dielectric substrate. Each unit cell contains metallic strips separated by a gap that provides capacitive coupling for TE-polarized surface waves. To enable temporal modulation, the strips are connected through vias to varactor diodes located below the bottom metallization layer. The unit cell and the eight-cell structure, as modelled in CST, follow the design of Ref. [13] and are shown in Figure 2.

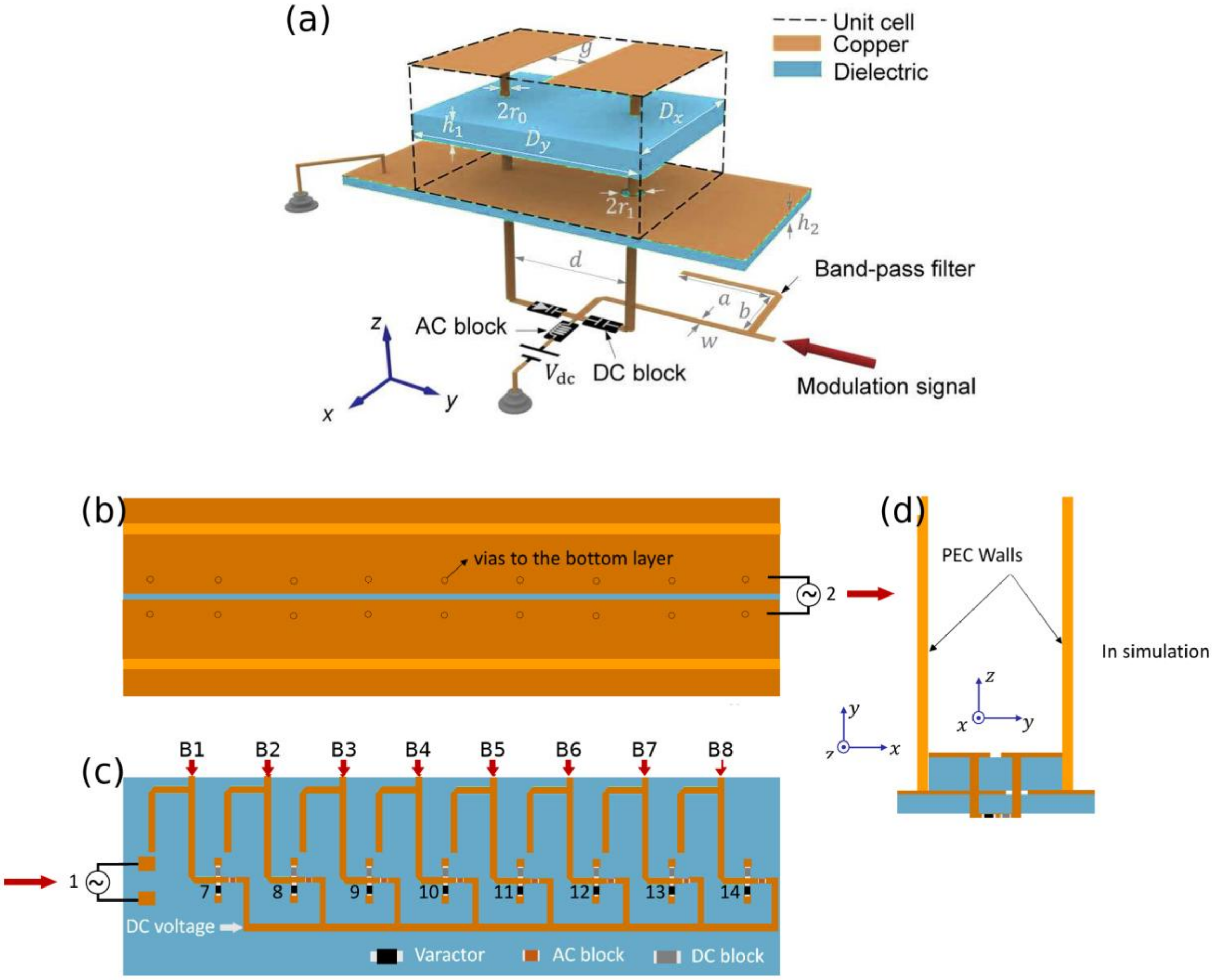

Figure 2: Metasurface used in the CST simulations. (a) Unit cell of the capacitive metasurface (dashed frame), repeated periodically along the propagation direction; copper strips separated by a gap g on a dielectric substrate are connected through vias to the varactor circuitry below the ground plane, with DC-block and AC-block elements and a band-pass filter for the modulation signal. (b) Top view, showing the vias to the bottom layer, and (c) bottom view of the eight-cell structure, showing the varactors, the AC-block and DC-block elements and the DC bias line. The red arrows mark the signal path and the bias inputs: the input port (1), the output port (2) and the eight bias ports B1-B8, one per unit cell from left to right. (d) Side view with the PEC walls used in the simulation. In the present work the eight varactors are divided into two bias groups, A (cells 1-4) and B (cells 5-8).

The metasurface is divided into two sections; the first four-unit cells are controlled by Switch A, and the last four-unit cells are controlled by Switch B. Each switch toggles the bias voltage applied to its respective varactors, rapidly reducing the effective surface capacitance from $C_0 = 25\,\text{pF}$ to $C_1 = 3\,\text{pF}$. The temporal profile of the switching is modeled as a step function, with the transition occurring on a timescale much shorter than the surface-wave oscillation period.

## 3.2 Full-Wave Simulation

Full-wave simulations are performed using commercially available CST Studio Suite with the transient solver [43] and Python coding, following the EM/circuit co-simulation approach used for varactor-loaded metasurfaces [13]. The metasurface is excited by a surface-wave source at the input port, and the time-domain electric and magnetic fields are recorded at the output port and at probe locations along the surface. Two switching sequences are as follows,

- **Forward sequence (Switch A→B):** Switch A is activated at $t = 3.0\,\text{ns}$. Switch B is activated at $t = 3.5\,\text{ns}$.

- **Reverse sequence (Switch B→A):** Switch B is activated at $t = 3.0$ ns, and Switch A is activated at $t = 3.5$ ns.

In both cases, the total capacitance change and the final capacitance value are identical; only the spatial order of actuation differs.

## 4. Results and Analysis

### 4.1 Simulation Verifications

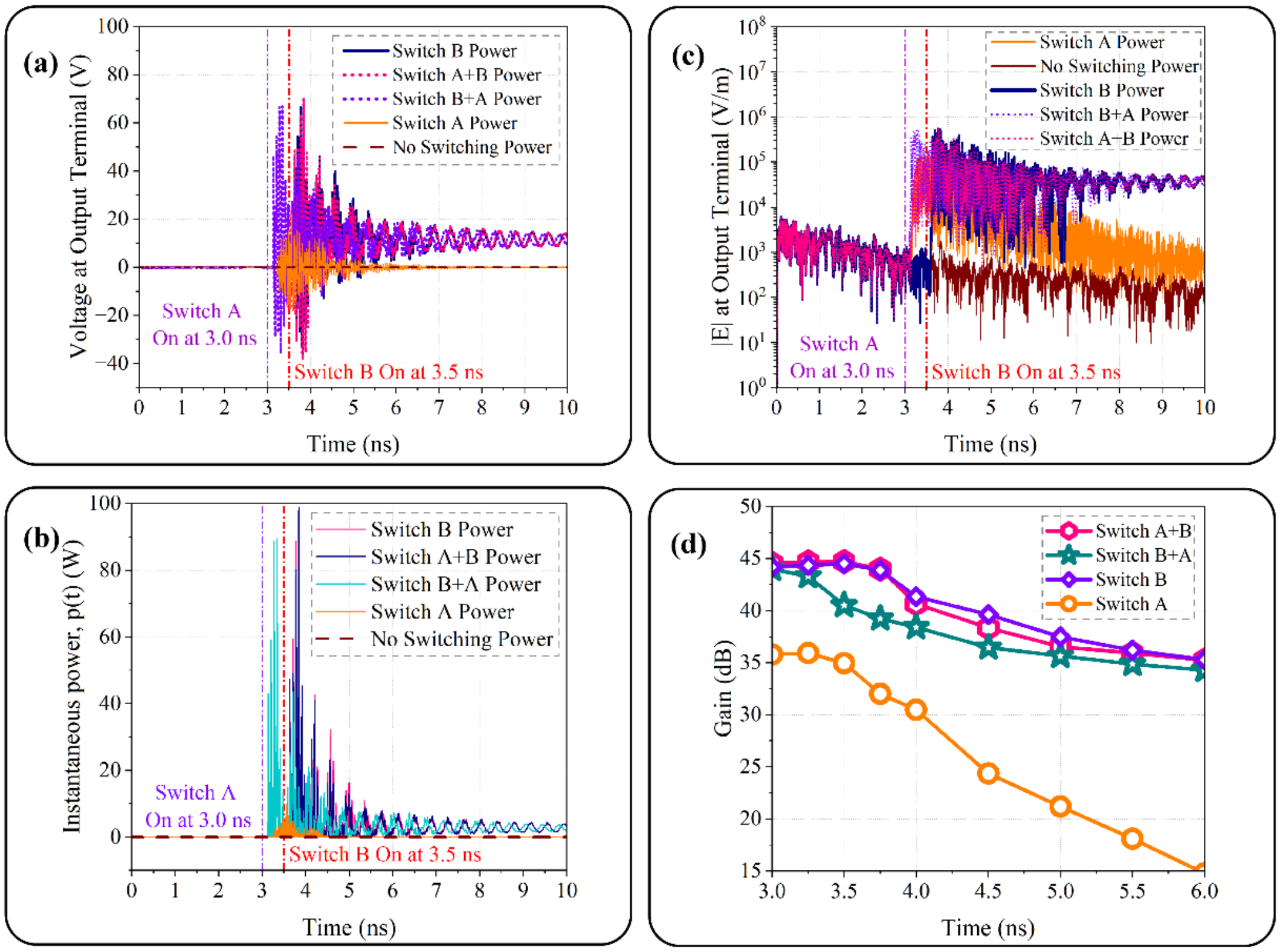

Figure 3. Output response of the sequentially switched metasurface. Group A (cells 1–4) and group B (cells 5–8) are switched by 1 V control pulses. “A” and “B” are each group switched alone, at 3.0 ns and 3.5 ns respectively. “A+B” (forward) switches A at 3.0 ns and B at 3.5 ns. “B+A” (reverse) switches B at 3.0 ns and A at 3.5 ns. “No switching” is the unswitched structure with the same incident pulse. Dash-dotted vertical lines mark the 3.0 ns and 3.5 ns pulse times of the A+B sequence. (a) Voltage as a function of time in nanoseconds at output terminal. (b) Instantaneous power transmission at the output terminal for a certain duration of time. (c) Absolute value of electric field for the duration of simulation time. (d) RF-band (>1 GHz) average-power gain relative to the incident average power (0–3 ns), versus the start of the analysis window (window end fixed at 10 ns).

According to Figure 3a without switching output voltage never exceeds 0.36 V, so the incident pulse is invisible on this scale. Switching raises the response by about two orders of magnitude. Switch A alone gives a 22 V transient that rings down within a few nanoseconds. Switch B alone reaches 67 V and then settles near +11.5 V with a 2-3 GHz ripple instead of returning to zero. That offset is the bias network recharging after the step. Below 1 GHz it carries 64-68% of the output port energy between 3 and 10 ns, so it is not a propagating wave. Physically, lowering the varactor capacitance lowers the sheet capacitance, and the surface-wave decay constant $\alpha = \mu_0 \omega^2 C$ falls with it [14]. An abrupt capacitance decrease can upshift the surface-mode frequency and excite transient radiation [14, 44]. This provides a possible interpretation of the higher-frequency ringing observed here. Order enters mainly through timing. For the switch combinations, B+A bursts at about 3.1 ns because B fires first, and combination A+B shows its large burst after 3.5 ns, yet the peaks, 66.9 V and 70.3 V, differ by only 5%. The first 0.6 ns of B+A is identical to B alone delayed by 0.5 ns. Each group therefore contributes a reproducible, time-shifted response, which is what makes a forward and a reverse reference possible.

For Figure 3b, since the output port is having a resistive element, $p = V^2/RL$ is never negative and adds no information beyond V, but it is the natural bridge to energy. Peaks reach 99 W for A+B, 90 W for B+A, 89 W for B and 10 W for A, against 2.6 mW without switching. Integrals are more meaningful than peaks. Between 3 and 10 ns the port receives 26.2 nJ (A+B), 26.5 nJ (B+A), 25.6 nJ (B) and 1.2 nJ (A). Of this, 9.3, 8.2, 8.6 and 1.2 nJ respectively are RF. The whole incident pulse carries only about $1.5 \times 10^{-4}$ nJ, so the RF energy ratio is 48 dB (39 dB for A). Order shows in the stage split. In B+A the early cluster at 3.1–3.4 ns carries 4.8 nJ of RF energy before the second pulse, against 0.3 nJ in A+B, an order contrast of −0.88, while the contrast in total energy is only +0.06. The order is therefore encoded in when the energy arrives, not how much arrives. The energy is unlikely to come from the incident wave. For an abrupt capacitance step, surface-mode amplification is possible through energy exchange with the modulation source [1, 9, 14]. The surface-mode power gain in Ref. [14] is not directly equivalent to the integrated output-port energy ratio reported here. The 48 dB ratio is consistent with the bias supply doing work on the varactors. A source-off control run is needed to test this interpretation. B supplies 92% of the A+B RF energy, and A+B equals 0.94 times the sum of A and B.

In Figure 3c the probe closest to the output port, above the surface, aims to shows the full dynamic range on the logarithmic scale. Before switching the field is $10^2$-$10^3$ V/m, left over from the incident pulse. After the pulses it reaches 0.17 MV/m for A and 0.55-0.61 MV/m for B, A+B and B+A. That is roughly three orders of magnitude above the unswitched run, which sits near $10^2$ V/m at late times. The RMS field gain between 3 and 10 ns, relative to the incident level, is 21 dB for A and 33 dB for the other three cases (35 and 47 dB relative to the unswitched run over the same window). Physically, at fixed propagation constant a capacitance decrease can weaken transverse confinement and increase the amplitudes of scattered surface waves [14]. The near-surface probe records the resulting local field. A is the group farther from the output port 2, which is consistent with its weaker response here. A+B and B+A coincide after about 5 ns and differ only in the first few nanoseconds, as expected if both orders end in the same final state. The 3-5$\times 10^4$ V/m plateau is the quasi-static field of the 11.5 V offset. Because |E| is rectified, that field cannot be separated from wave content, which is exactly why the spectral analysis uses V instead.

Lastly, Figure 3d tries to test whether a quoted gain depends on where the analysis window starts. For B, A+B and B+A the gain is 44-45 dB for a window starting at 3.0 ns and falls to 34-35 dB at 6.0 ns. For A it falls from 36 dB to 15 dB. The decline is the signature of a transient behavior. Most of the energy arrives within about 2 ns of the pulses and is delivered by about 5 ns, so a later window excludes the burst and the average is diluted by the quiet remainder. Switch A falls fastest because its response is the weakest and rings down quickest. The other three retain a slowly decaying 1-5 GHz ripple that holds about a fifth of their RF energy. B+A lies 0.5 dB below A+B at the 3.0 ns start, growing to 1 dB at 6.0 ns. The 0.5 dB at 3.0 ns matches the 12% RF energy difference between orders. For the sensing idea this graph is both a warning and a design rule. A time-averaged gain only means something with its window stated, so an external-wave detector should use energy statistics over a fixed, calibrated window.

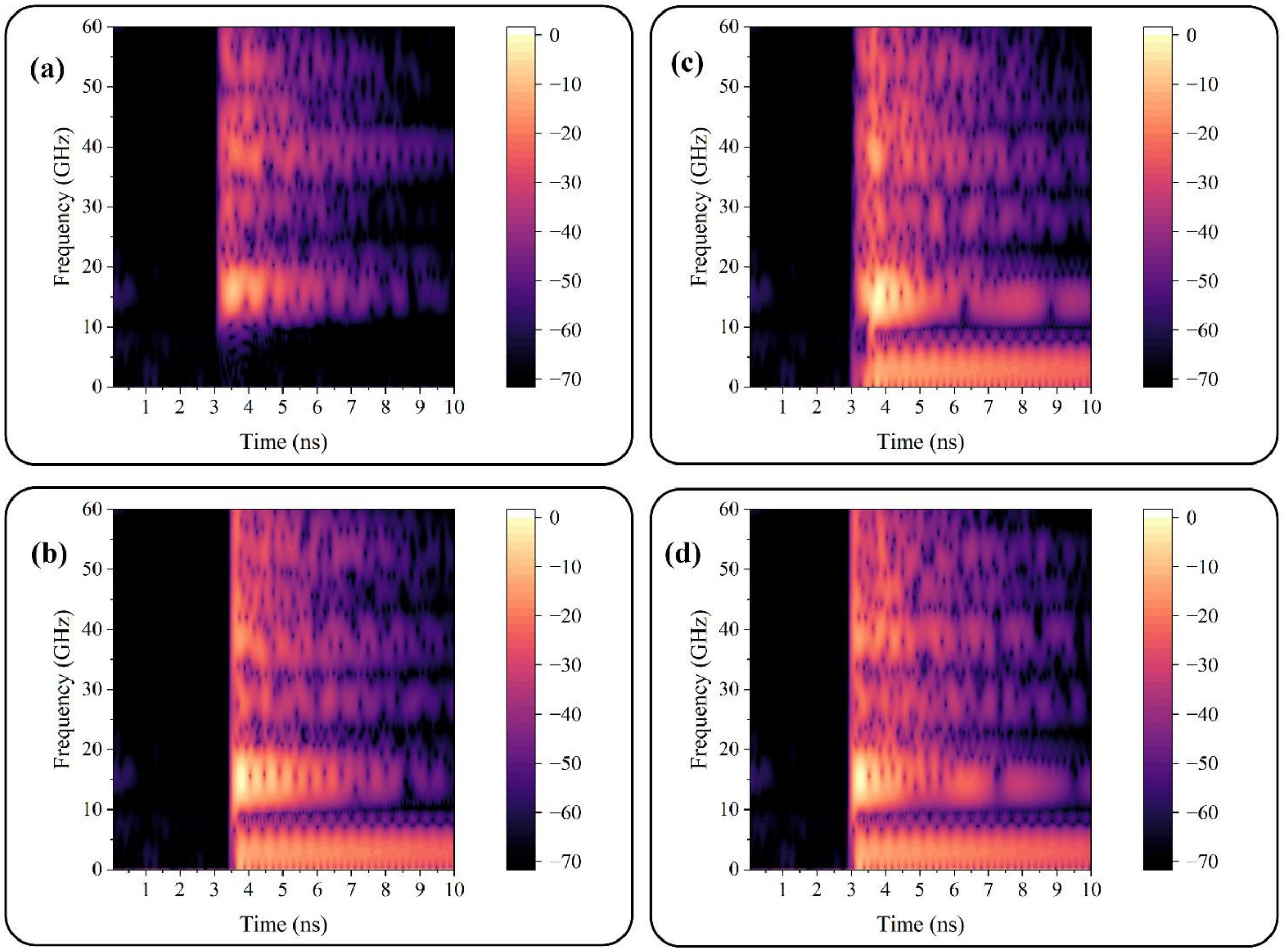

Figure 4: A profile illustration of Short-time Fourier spectrograms of the RF part of the output-port voltage for (a) switch A alone, (b) switch B alone, (c) switch A followed by switch B and (d) switch B followed by switch A. Pulses occur at 3.0 and 3.5 ns as in Fig. 3; in (d) B is switched first. A Hann window of 0.4 ns and a 0.05 ns hop were used. All panels share one color scale in decibels relative to the global maximum over the four cases.

Figure 4 uses short-time Fourier analysis with Hann windowing [45, 46]. Switching creates energy at new frequencies at the moment of the pulse, rather than shifting a line that was already present. Before the pulses the output sits near the floor of the scale, apart from a faint residue near 15 GHz below 1 ns from the incident pulse. At the onset (3.2, 3.6, 3.2 and 3.1 ns in (a)-(d)) a vertical edge spans the whole 0–60 GHz range, the signature of an impulsive excitation. The energy then condenses into a band at 14–17 GHz that is brightest in all four panels. We notice spectral peaks at 16.7, 14.0, 14.1 and 13.9 GHz. At the burst peak the spectral energy exceeds the incident pulse at the same frequency by 52-59 dB. Abrupt temporal interfaces can generate frequency-shifted modes [14, 44], but this spectral ratio alone cannot distinguish frequency conversion from direct excitation by the bias transient. The band is plausibly a resonance of the switched structure. The incident pulse is broadband, so no single $\omega_0$ exists to compare with, and a frequency translation cannot be tested with this excitation. Figure 4a has no persistent band below 10 GHz, while Figure 4b-d keep one to the end of the record. That band matches the 2-3 GHz ripple on the port voltage and the bias network recharging after the step, and it holds about 20% of the RF energy of B-containing cases, and none for A. Order appears only as timing: the 14–17 GHz band is brightest near 3.8 ns in Figure 4c and near 3.3 ns in Figure 4d. The 0.4 ns window, with a frequency resolution of a few GHz, blurs the 0.5 ns gap between the pulses, consistent with the time–frequency resolution trade-off of windowed

Fourier analysis [45, 46]. For fingerprinting this is the useful split; frequency content belongs to the structure and timing belongs to the protocol.

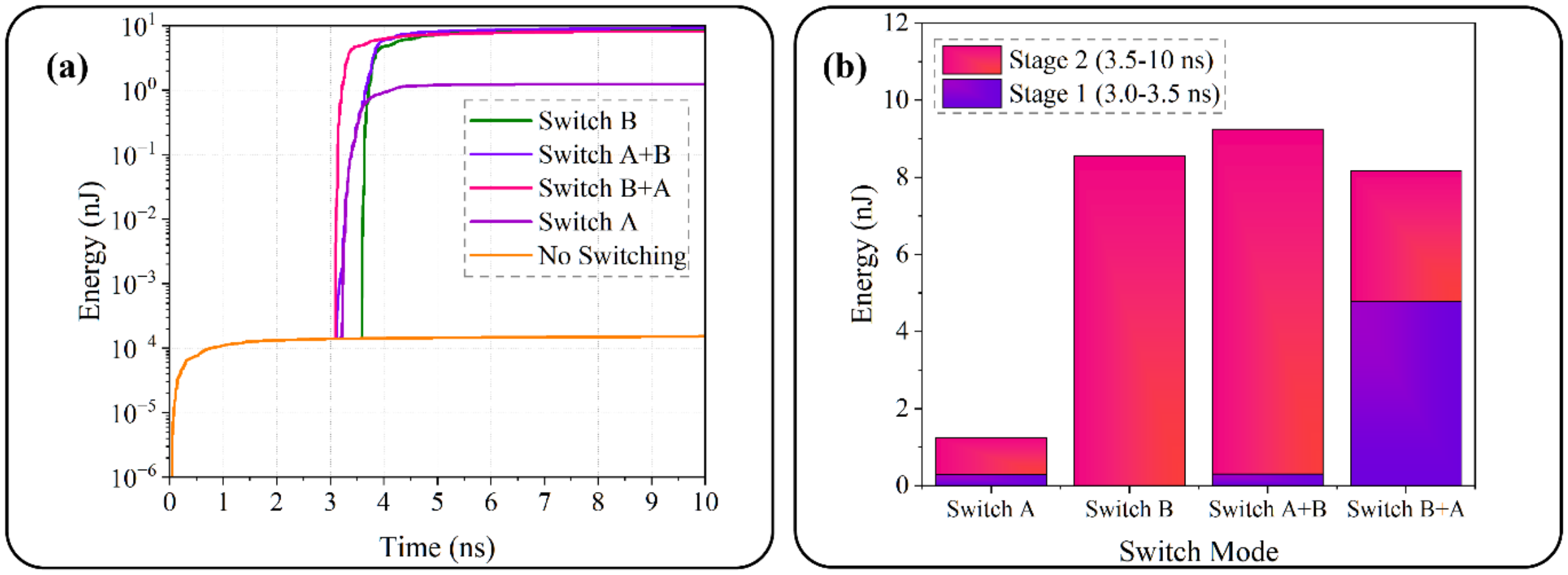

Figure 5 Energy delivered to the output port. (a) Cumulative RF energy absorbed by the 50 $\Omega$ output port load versus time, on a logarithmic axis, for the unswitched structure and for A, B, A+B and B+A. (b) RF energy delivered in stage 1 (3.0–3.5 ns, before the second pulse) and stage 2 (3.5–10 ns), stacked, for each switching mode. Energies are time integrals of $V^2/R_L$.

In the above figure, Figure 5a, the cumulative curves aims to show that all of the gain is delivered in a few steps, and that the order sets only when. The unswitched structure accumulates $1.5 \times 10^{-4}$ nJ by 10 ns. After the pulses the B-containing curves rise by about 4.7 orders of magnitude, a ratio near 47-48 dB, and A alone settles at 1.2 nJ. B+A rises first, by about 3.1 ns, A+B follows, by about 3.2 ns, and B alone steps at about 3.6 ns. Within about a nanosecond of the second pulse the three B-containing curves converge on 8.2–9.3 nJ and then creep upward through the low-GHz ripple. The staircase is what a switched reactive element does. At fixed capacitor charge, a fall in capacitance raises the stored energy $Q^2/2C$. Energy injection by temporal modulation is consistent with established surface-wave amplification theory [9, 14]. The 47-48 dB output-port energy ratio is consistent with the bias supply doing work on the varactors, an interpretation that requires a source-off control run. Figure 5b separates the budget from the schedule. The totals are 9.25 nJ for A+B and 8.18 nJ for B+A, which differ by 12%, and B alone supplies 92% of A+B, so the combination nearest the output fixes the amount. The stage split is far more sensitive, meaning, stage 1 delivers 0.30 nJ in A+B and 4.8 nJ in B+A, a stage-1 contrast of -0.88 against +0.06 for the total. Plotting each order as a point (A+B, B+A), the two orders lie on a line of nearly constant sum. A perturbation that changes timing would slide a measurement along that line, while one that adds or removes energy would leave it. This geometry is the basis of the detection scheme we propose.

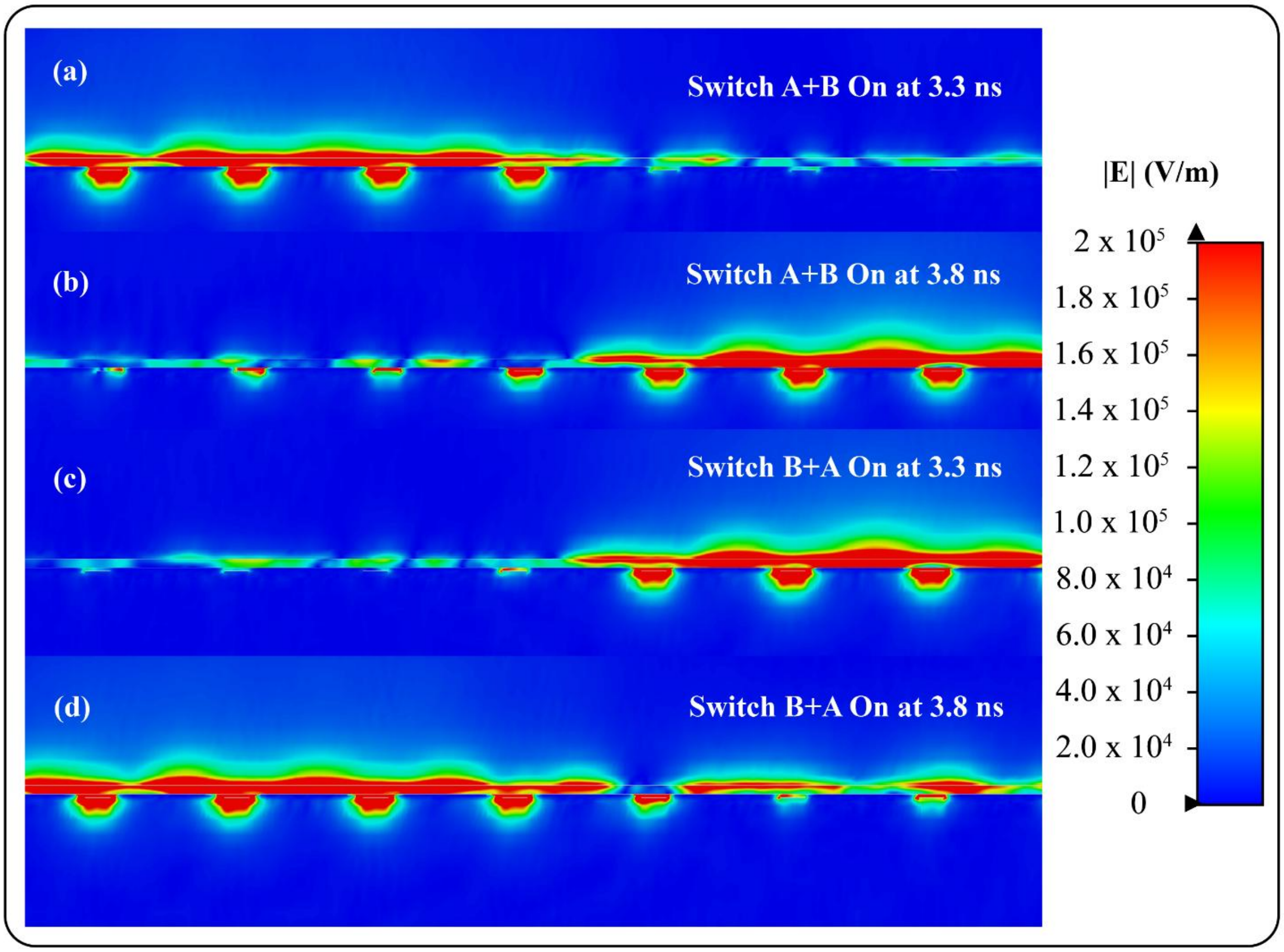

Figure 6: Field profile demonstrating Electric-field magnitude snapshots during sequential switching. $|E|$ in a cross-section through the eight-cell metasurface, with group A on the left (cells 1–4) and group B on the right (cells 5–8), for A followed by B at (a) 3.3 ns and (b) 3.8 ns, and for B followed by A at (c) 3.3 ns and (d) 3.8 ns. The snapshots are taken 0.3 ns after the first and second pulse, respectively. The color scale saturates at $2×10^5$ V/m, whereas the near-surface probe records peak up to $6×10^5$ V/m in the same runs, so red regions are lower bounds.

Lastly for Figure 6 the maps try to depict where each group injects its response and how that response follows the switching sequence. In Figure 6a, 0.3 ns after A fires, the strong field sits on the left half: a red band above the sheet that fades toward the right, with hot spots under cells 1-4 at the varactor gaps, where the capacitance has just changed. The right cells are almost dark because B has not yet switched. In Figure 6b, 0.3 ns after B fires, the pattern moves to the right half, with the red band above cells 5-8 and hot spots under three of them, while the left half retains only weak spots. The reverse order mirrors this. Figure 6c at 3.3 ns, with B first, resembles Figure 6b, and Figure 6d at 3.8 ns, with A second, resembles Figure 6a. At a given instant the field map is therefore set by which group fired about 0.3 ns earlier, not by the order. This agrees with the finding that each group responds with the same time-shifted waveform and that the two responses add apart from an interaction term holding 16–26% of the RF energy. The faint residue in the previously switched half of Figure 6b and Figure 6d is the visible part of that interaction. The maps also explain the energy asymmetry where the red band over B lies next to the output port, whereas the response of A must cross the B region before it reaches the port. For sensing, this spatial ordering is the prerequisite: an interferer present at A at 3.0 ns and at B at 3.5 ns is sampled at different places and times in the two orders, which is what a forward–reverse pair could exploit. Related time-modulated metasurfaces have been investigated for wave coupling and sensing [14, 37].

## 4.2 Theoretical Verification of Voltage and Gain Dynamics

To interpret the numerical simulations, we derive a simple analytical model for the output voltage and gain based on temporal boundary conditions. Temporal multilayer scattering provides a related framework for sequential time interfaces [40, 44, 47]; the spatially separated switching model below is an approximation developed in this work. For a TE-polarized surface wave propagating along capacitive boundary, the dispersion relation is given by [14]:

$$\boldsymbol{\beta}^2 = \mathbf{k}_0^2\left(\mathbf{1} + \boldsymbol{\eta}_0^2\boldsymbol{\omega}^2\mathbf{C}^2\right) \tag{1}$$

where $\mathbf{k}_0 = \boldsymbol{\omega}\sqrt{\boldsymbol{\mu}_0\boldsymbol{\epsilon}_0}$ and $\boldsymbol{\eta}_0 = \sqrt{\boldsymbol{\mu}_0/\boldsymbol{\epsilon}_0}$. For a fixed propagation constant $\boldsymbol{\beta}$, the eigenfrequency $\boldsymbol{\omega}$ is inversely proportional to the surface capacitance $\mathbf{C}$. Thus, a jump from $\mathbf{C}_0$ to $\mathbf{C}_1$ results in a frequency upshift $\boldsymbol{\omega}_1/\boldsymbol{\omega}_0 \approx \mathbf{C}_0/\mathbf{C}_1 = \mathbf{25/3} \approx \mathbf{8.33}$.

For an ideal spatially uniform temporal jump at a lossless capacitive boundary, continuity of the electric field and the appropriate magnetic-field component yields the electric-field transmission, $\mathbf{T_E}$ and reflection $\mathbf{R_E}$ coefficients [14]:

$$\mathbf{T_E} = \frac{\mathbf{1}}{\mathbf{2}}\left(\mathbf{1} + \frac{\boldsymbol{\omega}_1}{\boldsymbol{\omega}_0}\right) = \frac{\mathbf{1}}{\mathbf{2}}(\mathbf{1} + \mathbf{8.33}) = \mathbf{4.66} \tag{2}$$

$$\mathbf{R_E} = \frac{\mathbf{1}}{\mathbf{2}}\left(\mathbf{1} - \frac{\boldsymbol{\omega}_1}{\boldsymbol{\omega}_0}\right) = \frac{\mathbf{1}}{\mathbf{2}}(\mathbf{1} - \mathbf{8.33}) = \mathbf{-3.66} \tag{3}$$

In the forward sequence ($\mathbf{A} \rightarrow \mathbf{B}$), the wave first encounters Switch A, where its amplitude is multiplied by $\mathbf{T_{E,A}}$. It then propagates to Switch B, where the second temporal jump amplifies it again. The total forward voltage amplitude is:

$$\mathbf{V}_{\text{fwd}} = \mathbf{V_0 T_{E,A} T_{E,B}} = \mathbf{V_0}(\mathbf{4.66})^{\mathbf{2}} \approx \mathbf{21.7 V_0} \tag{4}$$

In the reverse sequence ($\mathbf{B} \rightarrow \mathbf{A}$), Switch B switches first. It amplifies the forward wave to $\mathbf{V_0 T_{E,B}}$ and generates a backward wave with amplitude $\mathbf{V_0 R_{E,B}}$. This backward wave propagates toward Switch A. When Switch A switches, the backward wave is transmitted forward with coefficient $\mathbf{T_{E,A}}$. The total output voltage is the superposition of the directly transmitted wave and the newly generated forward wave:

$$\mathbf{V}_{\text{rev}} = \mathbf{V_0 T_{E,B}} + \mathbf{V_0 R_{E,B} T_{E,A}} = \mathbf{V_0 T_{E,B}}\left(\mathbf{1} + \mathbf{R_{E,B}}\right) \tag{5}$$

Substituting the values in Equation 5:

$$\mathbf{V}_{\text{rev}} = \mathbf{V_0}(\mathbf{4.66})(\mathbf{1} - \mathbf{3.66}) = \mathbf{V_0}(\mathbf{4.66})(\mathbf{-2.66}) \approx \mathbf{-12.4 V_0} \tag{6}$$

The ratio of the voltage amplitudes is $\mathbf{V}_{\text{fwd}}/|\mathbf{V}_{\text{rev}}| = \mathbf{21.7/12.4} \approx \mathbf{1.75}$. Converting this voltage-amplitude ratio to decibels:

$$\boldsymbol{\Delta}\mathbf{G} = \mathbf{20log_{10}}(\mathbf{1.75}) \approx \mathbf{4.9}\text{ dB} \tag{7}$$

The idealised cascade model predicts the correct sign of the forward-reverse difference (the forward order is higher), but its 4.9 dB magnitude exceeds the difference seen in Figure 3d, where the Forward sequence (magenta hexagons) lies 0.5 dB above the Reverse sequence (teal stars) for a window starting at 3.0 ns, growing to 1 dB at 6.0 ns. This is likely because Eqs. (4)-(6) assume instantaneous, spatially uniform switching of a lossless propagating mode and do not include the bias-network response or the finite propagation delay between A and B. More general temporal scattering models account for phase accumulation and multiple scattering [40, 47]. The model is therefore used only to indicate the sign and order of the forward-reverse contrast, not the absolute gain. This gain difference can be used as a fingerprint to detect changes through external field disturbances.

## 5. Possible Experimental Setup

The proposed cascaded switching scheme can be implemented using a printed circuit board (PCB) metasurface with integrated varactor diodes [13]. The unit cell consists of metallic strips on a grounded dielectric substrate, with the strips connected through vias to varactors below the ground plane. The effective surface capacitance is controlled by the reverse bias voltage applied to the varactors [13]. To achieve the required switching speed, fast pulse-generation circuits may be used; step-recovery diode (SRD) circuits have demonstrated picosecond-scale pulses [48]. Rapid modulation has also been demonstrated in time-varying microwave structures [42, 44]. The metasurface is divided into two sections, each with its own bias line. The bias voltages are controlled by independent pulse generators, allowing the switching times $t_1 = 3.0\,\text{ns}$ and $t_2 = 3.5\,\text{ns}$ to be precisely set. A surface-wave source, such as a horn antenna or a microstrip launcher, excites the wave at the input port [13]. The output is monitored by a signal analyzer connected to a receiving probe at the output port. For interference detection experiments, an additional free-space antenna illuminates the metasurface with a weak probe wave during the amplification window. The proposed test is motivated by prior studies of wave coupling at time-varying boundaries and space-time-coded sensing [14, 37]. The forward and reverse sequences are performed alternately, and the differential gain $\Delta G(t)$ is computed from the recorded time-domain signals using a high-speed oscilloscope.

## 6. Conclusion

In this study, we have investigated forward and reverse cascaded temporal discontinuities in a time-modulated capacitive metasurface, demonstrating that the switching order provides a powerful degree of freedom for controlling surface-wave amplification. The forward sequence (from switch A to B, A+B sequence) yields slightly higher peak power, accumulated energy, and gain (by 0.5-1 dB) than the reverse sequence (from switch B to A, B+A sequence), while the two orders differ strongly in timing, with the largest divergence in the 3.1-3.4 ns stage-1 window. Our analytical model, based on temporal boundary conditions and reflection/transmission coefficients, reproduces the sign of this difference but overestimates its magnitude. The practical significance of this directional dependence lies in its application to differential interference detection. By exploiting the forward and reverse responses as an internal reference pair, external perturbations could in principle be detected and characterized; this remains to be demonstrated. The amplification of the surface wave is expected to magnify small perturbations, while differential sensing can mitigate shared disturbances in microwave sensors [49]. Noise and drift rejection in the proposed switching scheme remains to be quantified. This approach complements existing sensing modalities based on temporal exceptional points in photonic time crystals [12].

**Disclosures:** The authors announce no conflicts that affect their work.

**Data Availability:** The data supporting this study are available from the corresponding author upon reasonable request.